\documentclass[11pt,letterpaper]{article}
\usepackage[margin=1in]{geometry}
\usepackage{amsmath,amssymb,amsthm,booktabs,array}
\usepackage{tikz}
\usepackage{cite}
\usepackage{titling}
\usepackage[hidelinks]{hyperref}
\predate{}\postdate{}

\newtheorem{theorem}{Theorem}
\newtheorem{lemma}{Lemma}
\newtheorem{proposition}{Proposition}
\theoremstyle{remark}

\newcommand{\spn}{\operatorname{span}}
\newcommand{\F}{\mathbb F}
\newcommand{\vt}[1]{v_{#1}^{(t)}}

\hypersetup{
  pdftitle={Exact Storage--Repair-Bandwidth Tradeoff for Linear Exact-Repair Regenerating Codes},
  pdfauthor={Chao Tian}
}
\title{Exact Storage--Repair-Bandwidth Tradeoff for Linear
Exact-Repair Regenerating Codes}
\author{Chao Tian}
\date{}

\begin{document}
\maketitle

\begin{abstract}
We give a converse for the storage--repair-bandwidth tradeoff of
linear exact-repair regenerating codes for every $n>d\ge k\ge2$.
The bound matches the tradeoff attainable by cascade codes proposed by Elyasi and Mohajer.
We represent the packets that a helper sends to different destinations
by subspaces and attach a Vandermonde vector to each destination.
An ordered repair inequality and a deletion inequality relate
the resulting ranks at consecutive tensor orders. We combine these
inequalities in an induction on the segment index to obtain the converse. 
\end{abstract}

\section{Introduction}\label{sec:intro}
The storage--repair-bandwidth tradeoff relates the amount of data stored
at each of $n$ distributed nodes to the amount downloaded from each of
$d$ helper nodes to replace a failed node, where any $k$ nodes must allow
reconstruction of the original data. Dimakis et al.~\cite{dimakis2010network}
characterized this tradeoff under functional repair, which allows a
replacement node to store new data as long as the system retains its
reconstruction and repair capabilities. Exact repair requires the
replacement to reproduce the original contents of the failed node.
The characterization of the $(4,3,3)$ system in~\cite{tian4} showed
that this additional requirement can strictly reduce the achievable rate region.

For linear codes with $k=d=n-1$, Prakash and Krishnan~\cite{linear}
derived a tight converse that matches the tradeoff achieved by the
layered codes of Tian et al.~\cite{layered}. Duursma~\cite{duursma2018shortened}
obtained outer bounds for general linear exact-repair regenerating
codes by studying shortened codes, recovering the tight converse
when $k=d=n-1$. The determinant codes of Elyasi and
Mohajer~\cite{elyasi2016determinant} attain the optimal tradeoff for
linear codes with $k=d\le n-1$. More recently, the information-theoretic optimality (i.e., allowing nonlinear codes) of the determinant codes was established for arbitrary exact-repair codes
with $k=d$ using a conditional copying argument~\cite{tian2026exact}.

For general $(n,k,d)$, several information-theoretic outer bounds
have been developed~\cite{mt,sasidharan}, and the exact tradeoff has
been characterized for some special cases, including $k=3$ and
$d=n-1$~\cite{sasidharan}, and $k=4$ and $n>d\geq k$ \cite{mohajer2026information}. 
On the achievability side, Elyasi and
Mohajer~\cite{elyasi2020cascade} proposed cascade codes for general $(n,k,d)$, extending
the determinant-code construction and providing improved achievable
tradeoffs for previously unresolved parameter regimes. Duursma et al.~\cite{duursma2021multilinear} subsequently
developed an alternative construction based on multilinear algebra,
known as Moulin codes, achieving the same tradeoff. It has been
conjectured that the tradeoff attained by these constructions is optimal.
A complete characterization for general $(n,k,d)$ has remained open
even within the class of linear codes.

We establish a tight converse for linear exact-repair regenerating
codes for every $n>d\ge k\ge2$, allowing arbitrary linear storage and
repair functions. The bound matches the tradeoff achieved by cascade
codes (and Moulin codes) together with space sharing. This establishes
the optimality of both constructions within the class of linear codes
and extends the previous characterization for $k=d$ to arbitrary
recovery and repair thresholds. The converse proof groups repair packets by helper. For each helper,
we lift the packet spaces by attaching a Vandermonde vector to
each destination. The order-one ranks give the usual bandwidth
bound by ordered repair. Retaining these ranks allows us to use
a deletion inequality to pass to order two and prove the first
segment of the tradeoff. More generally, at fixed $k$ and $d$,
the induction for segment $m$ combines deletion at order $m$ and
ordered repair at order $m+1$. 

The rest of the paper is organized as follows. In Section \ref{sec:notation} we introduce the problem definition, notation, and achievability result via cascade codes. Section \ref{sec:main} states the main theorem. Section \ref{sec:ranktools} provides the algebraic tools for analyzing lifted spaces, and Section \ref{sec:proof} applies these tools to the regenerating code problem and proves the main theorem. Section \ref{sec:conclusion} concludes the paper. 

\section{Notation and Achievability}\label{sec:notation}

\subsection{Problem Definition}\label{subsec:problem}
Let $[n]=\{1,\ldots,n\}$ and fix integers $n>d\ge k\ge2$.
In an $(n,k,d)$ exact-repair regenerating code, a file $F$,
uniformly distributed over a finite alphabet $\mathcal{F}$, is
encoded and stored at $n$ nodes. We denote encoding functions by
$\phi$ and decoding functions by $\psi$. Node $i$ stores
$\mathsf W_i=\phi_i(F)$. For a set $\mathcal{K}\subseteq[n]$, let
$\mathsf W_{\mathcal{K}}=(\mathsf W_i)_{i\in\mathcal{K}}$, in increasing
order of the node indices. The code must satisfy two requirements.

\paragraph{File reconstruction.}
A data collector can recover the file from the contents of any
$k$ nodes. Thus, for every $\mathcal{K}\subseteq[n]$ with $|\mathcal{K}|=k$, there is
a decoding function $\psi_{\mathcal{K}}$ such that
\begin{equation}\label{eq:file-recovery}
 \psi_{\mathcal{K}}(\mathsf W_{\mathcal{K}})=F .
\end{equation}

\paragraph{Exact repair.}
When node $i$ fails, its replacement contacts any set
$\mathcal{H}\subseteq[n]\setminus\{i\}$ of $d$ surviving nodes (i.e., $|\mathcal{H}|=d$).
Each helper $\ell\in\mathcal{H}$ sends a repair message computed
from its own stored contents. The replacement must reproduce
the original contents of node $i$. More precisely, for every
$i$ and $\mathcal{H}$ as above, there are functions
$\phi_{\ell\to i}^{\mathcal{H}}$ and $\psi_i^{\mathcal{H}}$ such that
\begin{equation}\label{eq:exact-repair}
 \mathsf S_{\ell\to i}^{\mathcal{H}}
   =\phi_{\ell\to i}^{\mathcal{H}}(\mathsf W_\ell),\quad \ell\in\mathcal{H},
 \qquad
 \psi_i^{\mathcal{H}}\bigl((\mathsf S_{\ell\to i}^{\mathcal{H}})_{\ell\in\mathcal{H}}\bigr)
   =\mathsf W_i .
\end{equation}
The repair functions may depend on the helper set $\mathcal{H}$. Both~\eqref{eq:file-recovery} and~\eqref{eq:exact-repair} must hold
for every file realization.

\paragraph{Storage and repair bandwidth.}
Write $M=H(F)=\log|\mathcal{F}|>0$. With a storage budget of
$\alpha$ per node and a repair-bandwidth budget of $\beta$ per
helper, we require
\[
 H(\mathsf W_i)\le\alpha,\qquad
 H(\mathsf S_{\ell\to i}^{\mathcal{H}})\le\beta
\]
for all admissible indices. The total repair-bandwidth budget for
one failed node is $d\beta$. Define the normalized storage and
per-helper repair bandwidth by
\[
 \bar\alpha=\frac{\alpha}{M},\qquad
 \bar\beta=\frac{\beta}{M}.
\]
The rate region $\mathcal{R}_{n,k,d}$ is the closure of all such
pairs $(\bar\alpha,\bar\beta)$ over uniform files, exact-repair
codes and feasible budgets. The storage--repair-bandwidth tradeoff
is the lower boundary of this region. 

\subsection{Linear Codes}\label{subsec:linear}
For a linear code, we take $\mathcal{F}=\F^M$ for a finite field $\F$ and measure
all entropies in field symbols, using logarithms to base $|\F|$.
Represent a file realization by a column vector $x\in\F^M$. 
We denote the matrices representing $\phi$ and
$\psi$ by $\boldsymbol{\Phi}$ and $\boldsymbol{\Psi}$, respectively,
with the same indices as the corresponding functions. The subscript
$i$ identifies a storage node, and $\ell\to i$ identifies a repair
message from helper $\ell$ to failed node $i$. Since the entropy of a linear image of a uniform
file equals the rank of its matrix, we may take $\alpha$ and
$\beta$ to be integer symbol counts. Thus
\begin{align}
 w_i&=\phi_i(x)=\boldsymbol{\Phi}_i x,
 &\boldsymbol{\Phi}_i&\in\F^{\alpha\times M},\label{eq:storage-matrix}\\
 s_{\ell\to i}^{\mathcal{H}}
 &=\phi_{\ell\to i}^{\mathcal{H}}(w_\ell)
   =\boldsymbol{\Phi}_{\ell\to i}^{\mathcal{H}}w_\ell,
 &\boldsymbol{\Phi}_{\ell\to i}^{\mathcal{H}}&\in\F^{\beta\times\alpha}.
 \label{eq:helper-matrix}
\end{align}
The repair message is therefore a linear measurement of the file
with matrix $\boldsymbol{\Phi}_{\ell\to i}^{\mathcal{H}}\boldsymbol{\Phi}_\ell$.
Redundant measurements can
be removed by choosing a row basis, and shorter vectors can be
padded with zeros. 

For $\mathcal{K}=\{i_1,\ldots,i_k\}$ and $\mathcal{H}=\{\ell_1,\ldots,\ell_d\}$,
with indices in increasing order, define the two stacked matrices
\[
 \boldsymbol{\Phi}_{\mathcal{K}}=
 \begin{bmatrix}
   \boldsymbol{\Phi}_{i_1}\\ \vdots\\ \boldsymbol{\Phi}_{i_k}
 \end{bmatrix}\in\F^{k\alpha\times M},
 \qquad
 \mathbf{U}_i^{\mathcal{H}}=
 \begin{bmatrix}
   \boldsymbol{\Phi}_{\ell_1\to i}^{\mathcal{H}}\boldsymbol{\Phi}_{\ell_1}\\
   \vdots\\
   \boldsymbol{\Phi}_{\ell_d\to i}^{\mathcal{H}}\boldsymbol{\Phi}_{\ell_d}
 \end{bmatrix}\in\F^{d\beta\times M}.
\]
The data collector observes $w_{\mathcal{K}}=\boldsymbol{\Phi}_{\mathcal{K}} x$ and the replacement
for node $i$ observes $u_i^{\mathcal{H}}=\mathbf{U}_i^{\mathcal{H}}x$.
The two decoding functions take the form
\[
 \psi_{\mathcal{K}}(w_{\mathcal{K}})=\boldsymbol{\Psi}_{\mathcal{K}} w_{\mathcal{K}},\qquad
 \psi_i^{\mathcal{H}}(u_i^{\mathcal{H}})
       =\boldsymbol{\Psi}_i^{\mathcal{H}}u_i^{\mathcal{H}}.
\]
Reconstruction and exact repair for every $x$ are equivalent to
the matrix identities
\begin{align}
 \boldsymbol{\Psi}_{\mathcal{K}}\boldsymbol{\Phi}_{\mathcal{K}}&=I_M,
 &\boldsymbol{\Psi}_{\mathcal{K}}&\in\F^{M\times k\alpha},\label{eq:reconstruction-matrix}\\
 \boldsymbol{\Psi}_i^{\mathcal{H}}\mathbf{U}_i^{\mathcal{H}}&=\boldsymbol{\Phi}_i,
 &\boldsymbol{\Psi}_i^{\mathcal{H}}&\in\F^{\alpha\times d\beta}.
 \label{eq:repair-matrix}
\end{align}

For linear encoders, requiring linear decoders entails no further
restriction, as can be seen from the following two arguments. 
For file reconstruction, suppose that
$\boldsymbol{\Phi}_{\mathcal{K}}x=0$. Since the stored vectors
of the nodes in $\mathcal{K}$ uniquely determine the file, we
must have $x=0$. Hence
$\ker\boldsymbol{\Phi}_{\mathcal{K}}=\{0\}$,
and $\boldsymbol{\Phi}_{\mathcal{K}}$ has full column rank $M$; here $\ker$ is used to denote the kernel of the matrix. 
It therefore admits a left inverse
$\boldsymbol{\Psi}_{\mathcal{K}}$, satisfying
\eqref{eq:reconstruction-matrix}.
For exact repair, suppose that $\mathbf{U}_i^{\mathcal{H}}x=0$.
Then the file vectors $x$ and $0$ produce identical repair
messages. Since these messages uniquely determine the stored
vector at node $i$, we must have
$\boldsymbol{\Phi}_i x=\boldsymbol{\Phi}_i 0=0$.
Consequently,
\[
 \ker\mathbf{U}_i^{\mathcal{H}}
 \subseteq \ker\boldsymbol{\Phi}_i,
\]
or equivalently,
\[
 \operatorname{row}(\boldsymbol{\Phi}_i)
 \subseteq \operatorname{row}(\mathbf{U}_i^{\mathcal{H}}),
\]
where for any matrix $A$, we use $\operatorname{row}(A)$ to denote
the linear span of its rows over $\mathbb{F}$. 
Thus each row of $\boldsymbol{\Phi}_i$ is a linear combination
of the rows of $\mathbf{U}_i^{\mathcal{H}}$. Collecting the
coefficients of these linear combinations into a matrix
$\boldsymbol{\Psi}_i^{\mathcal{H}}$ yields
\eqref{eq:repair-matrix}.

We write $\mathcal{R}_{n,k,d}^{\mathrm{lin}}\subseteq\mathcal{R}_{n,k,d}$
for the closure of the normalized budget pairs achievable by
linear codes over all finite fields and all positive file sizes.
Our objective is to characterize $\mathcal{R}_{n,k,d}^{\mathrm{lin}}$.

\subsection{The Repair Array in the Dual File Space}\label{array}
For the converse, fix any $N=d+1$ nodes and relabel them as $[N]$.
For each $i\in[N]$, choose the helper set $\mathcal{H}=[N]\setminus\{i\}$.
This fixes one permissible repair procedure for each node, and
every $k$ of the selected nodes still recover the file. We suppress
the superscript $\mathcal{H}$ for these fixed procedures.

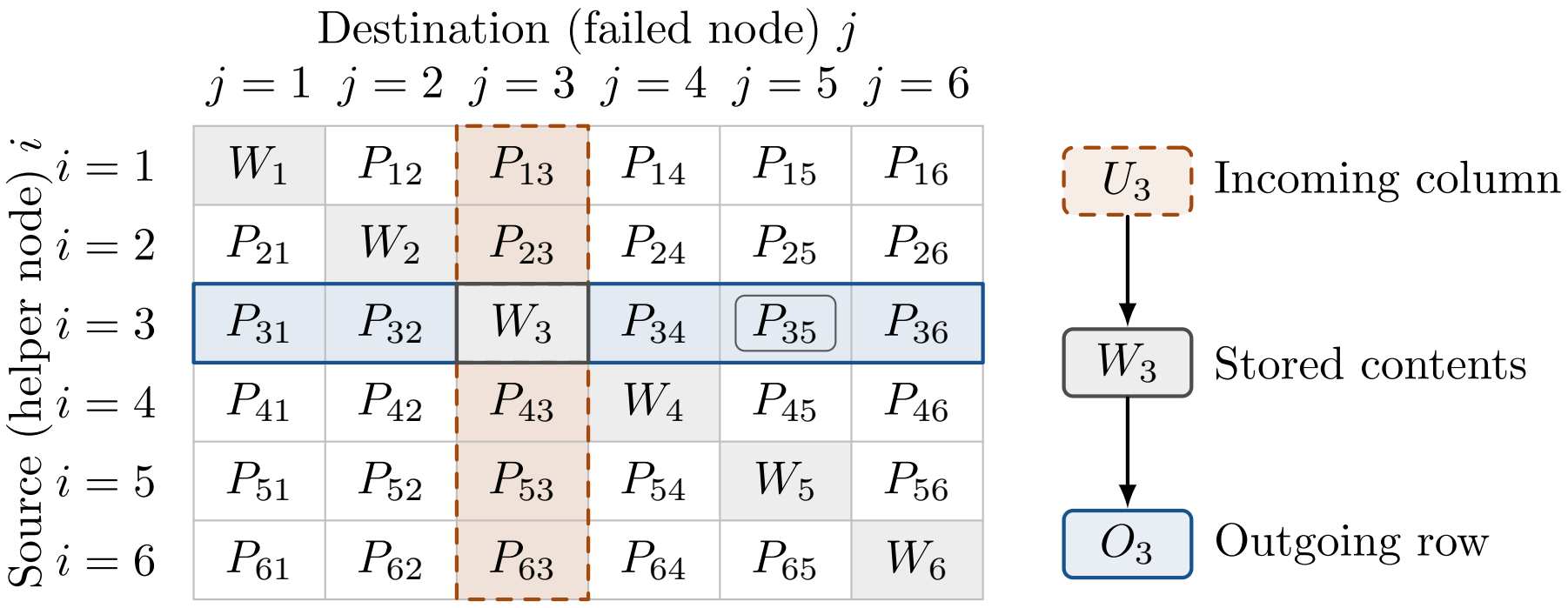
\begin{figure}[tb!]
\centering
\begingroup
\definecolor{sendblue}{RGB}{24,83,142}
\definecolor{receiveorange}{RGB}{164,73,14}
\begin{tikzpicture}[
  x=1cm,y=.6cm,font=\small,>=latex,line cap=round,line join=round,
  var/.style={rounded corners=2pt,minimum width=.97cm,
              minimum height=.51cm,inner sep=1pt,thick}]
  % Off-diagonal row and column of node 3. The diagonal is stored data.
  \foreach \rowstart/\rowend in {.5/2.5,3.5/6.5}{
    \fill[sendblue!12] (\rowstart,-3.5) rectangle (\rowend,-2.5);
  }
  \foreach \colstart/\colend in {-.5/-2.5,-3.5/-6.5}{
    \fill[receiveorange!16] (2.5,\colstart) rectangle (3.5,\colend);
  }
  \foreach \i in {1,...,6}{
    \fill[black!7] ({\i-.5},{-\i-.5}) rectangle ({\i+.5},{-\i+.5});
  }
  \foreach \p in {.5,1.5,...,6.5}{
    \draw[black!25] (\p,-.5)--(\p,-6.5);
    \draw[black!25] (.5,-\p)--(6.5,-\p);
  }
  \foreach \rowstart/\rowend in {.5/2.5,3.5/6.5}{
    \draw[sendblue,thick] (\rowstart,-3.5) rectangle (\rowend,-2.5);
  }
  \foreach \colstart/\colend in {-.5/-2.5,-3.5/-6.5}{
    \draw[receiveorange,thick,dashed] (2.5,\colstart) rectangle (3.5,\colend);
  }
  \draw[black!70,thick] (2.5,-3.5) rectangle (3.5,-2.5);
  \draw[black!65,rounded corners=2pt]
    (4.62,-3.35) rectangle (5.38,-2.65);
  \node at (3.5,.7) {Destination (failed node) \(j\)};
  \node[rotate=90] at (-.75,-3.5) {Source (helper node) \(i\)};
  \foreach \i in {1,...,6}{
    \node[anchor=east] at (.35,-\i) {\(i=\i\)};
    \node at (\i,0) {\(j=\i\)};
    \foreach \j in {1,...,6}{
      \ifnum\i=\j
        \node at (\j,-\i) {\(W_{\i}\)};
      \else
        \node at (\j,-\i) {\(P_{\i\j}\)};
      \fi
    }
  }
  % The arrows follow the subspace inclusions imposed by exact repair.
  \node[var,draw=receiveorange,dashed,fill=receiveorange!10]
    (incoming) at (7.6,-1.2) {\(U_3\)};
  \node[var,draw=black!70,fill=black!7]
    (stored) at (7.6,-3.5) {\(W_3\)};
  \node[var,draw=sendblue,fill=sendblue!10]
    (outgoing) at (7.6,-5.8) {\(O_3\)};
  \draw[->,thick] (incoming.south) -- (stored.north);
  \draw[->,thick] (stored.south) -- (outgoing.north);
  \node[anchor=west] at (8.12,-1.2) {Incoming column};
  \node[anchor=west] at (8.12,-3.5) {Stored contents};
  \node[anchor=west] at (8.12,-5.8) {Outgoing row};
\end{tikzpicture}
\endgroup
\caption{Stored spaces and repair packet spaces for \(N=6\) active nodes. The off-diagonal entries in column~3
span \(U_3\), which contains \(W_3\). In turn, \(W_3\) contains the
packet spaces in row~3, whose sum is denoted by \(O_3\). The outlined space
\(P_{35}\) represents the packet sent by node~3 to repair node~5.}
\label{fig:repair-array}
\end{figure}

Let $E=(\mathbb{F}^M)^*$ denote the dual of the file space,
i.e., the space of all linear functionals from $\mathbb{F}^M$
to $\mathbb{F}$. Each element of $E$ can be represented by
a row vector of length $M$, and $\dim E=M$. In the dual file space $E$, define
\[
 W_i=\operatorname{row}(\boldsymbol{\Phi}_i),\qquad
 P_{\ell i}=\operatorname{row}(\boldsymbol{\Phi}_{\ell\to i}\boldsymbol{\Phi}_\ell),
 \qquad U_i=\operatorname{row}(\mathbf{U}_i)=\sum_{\ell\ne i}P_{\ell i}.
\]
Equations~\eqref{eq:helper-matrix}, \eqref{eq:repair-matrix}
and~\eqref{eq:reconstruction-matrix} give, respectively,
\begin{align}
&P_{\ell i}\subseteq W_\ell,\, \forall i,\ell\in[N],\, i\neq \ell;\qquad W_i\subseteq U_i,\,\forall i\in[N];\label{dependencies1}\\
&\sum_{i\in\mathcal{K}}W_i=E,\, \forall \mathcal{K}\subseteq[N],\ |\mathcal{K}|=k. \label{dependencies2}
\end{align}
Consider the setting $(k,d)=(4,5)$, and take $N=6$. Figure~\ref{fig:repair-array} shows the repair array with the stored spaces on the diagonal. Column $i$ collects the packets
used to repair node $i$, and row $\ell$ collects the packets
sent by helper $\ell$. In particular, if
$O_\ell=\sum_{i\ne\ell}P_{\ell i}$, then
$O_\ell\subseteq W_\ell\subseteq U_\ell$.

Since the entropy of a linear transformation of a uniform
file equals the rank of its encoding matrix, the storage and
repair-bandwidth constraints in Section~\ref{subsec:problem}
can be expressed as
\[
 \dim W_i\le\alpha,\qquad
 \dim P_{\ell i}\le\beta,
\]
for all admissible indices.
Define the average storage and repair packet dimensions by
\begin{equation}\label{eq:average-ranks}
 a=\frac{1}{N}\sum_{i=1}^N\dim W_i\le\alpha,\qquad
 b=\frac{1}{N(N-1)}\sum_{i=1}^N\sum_{\ell\in [N]\setminus \{i\}}\dim P_{\ell i}\le\beta.
\end{equation}
%The notation $\av$ will be used to denote the uniform average over all
%admissible choices of the indicated labels. 

\subsection{Achievability by Cascade Codes}\label{subsec:cascade}

The cascade codes of Elyasi and Mohajer~\cite{elyasi2020cascade} provide
$k$ achievable points for the $(n,k,d)$ exact-repair coding
problem, indexed by a mode $m\in\{1,\ldots,k\}$.
The mode-$m$ cascade code achieves the parameter triple
\begin{equation}\label{mode}
 (\alpha,\beta,M)=(A_m,B_m,F_m),
\end{equation}
where
\begin{align*}
 A_m&=\sum_{s=0}^{m}\binom{k}{s}(d-k)^{m-s},\\
 B_m&=\sum_{s=1}^{m}\binom{k-1}{s-1}(d-k)^{m-s},\\
 F_m&=kA_m-\binom{k}{m+1},
\end{align*}
with the convention $0^0=1$ and $\binom{h}{s}=0$ for $s>h$. The corresponding normalized achievable points are
\begin{equation}\label{eq:cascade-points}
 (\bar\alpha_m,\bar\beta_m)
 =\left(\frac{A_m}{F_m},\frac{B_m}{F_m}\right),
 \qquad 1\le m\le k.
\end{equation}
The two extreme modes correspond to the minimum-bandwidth
and minimum-storage points, respectively.

Choose a common sufficiently large field for the cascade codes.
Space sharing on independent files, followed by closure and
allowance for larger budgets, gives the inner bound
\begin{equation}\label{eq:cascade-inner}
 \mathcal{R}_{k,d}^{\mathrm{cas}}
 =\operatorname{conv}
 \{(\bar\alpha_m,\bar\beta_m):1\le m\le k\}
 +\mathbb{R}_{\ge0}^{2}
 \subseteq\mathcal{R}_{n,k,d}^{\mathrm{lin}}.
\end{equation}
We establish a matching converse in the subsequent sections.

Several identities and comparisons will be useful later. By Pascal's identity
and the definitions of the cascade-code parameters, we have
\begin{equation}\label{eq:modefacts}
 A_m-(d-k+1)B_m=\binom{k-1}{m},\qquad
 (m+1)F_m=mkA_m+k(d-k+1)B_m.
\end{equation}
Furthermore, for $1\le m\le k-1$, the defining sums give
\begin{equation}\label{eq:mode-step}
 \begin{aligned}
 A_{m+1}&=(d-k)A_m+\binom{k}{m+1},\\
 B_{m+1}&=(d-k)B_m+\frac{m+1}{k}\binom{k}{m+1}.
 \end{aligned}
\end{equation}
Since
\[
 kB_m
 =\sum_{s=1}^{m}s\binom{k}{s}(d-k)^{m-s}
 \le mA_m,
\]
it follows from~\eqref{eq:mode-step} that
\begin{equation}\label{eq:positive-determinant}
 A_mB_{m+1}-A_{m+1}B_m
 =\binom{k}{m+1}
 \left(\frac{m+1}{k}A_m-B_m\right)>0.
\end{equation}
Thus $B_m/A_m$ is strictly increasing in $m$. By~\eqref{eq:modefacts},
\[
 \frac{F_m}{A_m}
 =k-\frac{k}{m+1}
 \left(1-(d-k+1)\frac{B_m}{A_m}\right).
\]
Since $(d-k+1)B_m\le A_m$, the ratio $F_m/A_m$
is also strictly increasing in $m$. Consequently,
\[
 \bar\alpha_1>\bar\alpha_2>\cdots>\bar\alpha_k=\frac1k.
\]
Similarly, using~\eqref{eq:modefacts},
\eqref{eq:mode-step}, and the definition of $F_m$, we obtain
\begin{align*}
 &F_mB_{m+1}-F_{m+1}B_m\\
 &\quad=\binom{k}{m+1}
 \left[mA_m-kB_m+\frac{k+1}{m+2}B_m\right]>0,
\end{align*}
where the inequality follows from $kB_m\le mA_m$.
Consequently,
\[
 \bar\beta_1<\bar\beta_2<\cdots<\bar\beta_k.
\]

\section{Main Theorem}\label{sec:main}
Segment $m$ joins the normalized cascade points of modes $m$
and $m+1$ in~\eqref{eq:cascade-points}. We state its supporting
inequality directly in terms of the two parameter triples.

\begin{theorem}\label{main}
For every $n>d\ge k\ge2$, the linear exact-repair rate region is
$\mathcal R^{\mathrm{lin}}_{n,k,d}=\mathcal R^{\mathrm{cas}}_{k,d}$.
For each $1\le m\le k-1$, every linear exact-repair code satisfies
\begin{equation}\label{eq:segment-bound} 
 A_mB_{m+1}-A_{m+1}B_m \le (F_mB_{m+1}-F_{m+1}B_m)\bar{\alpha}
          +(A_mF_{m+1}-A_{m+1}F_m)\bar{\beta}.         
\end{equation}
Equality holds at modes $m$ and $m+1$ of the cascade code. Together with
\begin{equation}\label{eq:outer-cuts}
 1\le k\bar{\alpha},\qquad 1\le\left[kd-\binom{k}{2}\right]\bar{\beta},
\end{equation}
these inequalities characterize the entire normalized tradeoff region.
\end{theorem}
Note that all three coefficients in~\eqref{eq:segment-bound}
are strictly positive by the properties established in
Section~\ref{subsec:cascade}.

\section{Linear Algebra Tools}\label{sec:ranktools}

In this section, we introduce the necessary linear algebraic tools for our analysis. The key idea is to 
consider two subspaces that share a nonzero direction $x$. In their sum,
the two occurrences of $x$ contribute only one dimension. On the other hand, if we give
the subspaces distinct field elements $z_1,z_2$ and replace the two occurrences
by $(x,z_1x)$ and $(x,z_2x)$, they now contribute two dimensions in the lifted subspace sum. We use
this idea to measure the overlap among the packets sent by one helper
to different destinations.

\subsection{Vandermonde Ranks}\label{liftdef}

Without loss of generality, we may assume that the field
$\mathbb{F}$ contains at least $N$ distinct elements.
Indeed, if $|\mathbb{F}|<N$, we may regard all the coding
matrices as matrices over a finite extension field
$\mathbb{L}\supseteq\mathbb{F}$ with $|\mathbb{L}|\ge N$.
A minor is nonzero over $\mathbb L$ exactly when it is nonzero
over $\mathbb F$. Thus the matrix ranks are preserved, and the
linear combinations witnessing~\eqref{dependencies1} and
\eqref{dependencies2} remain valid over $\mathbb L$. This preserves
$(\alpha,\beta,M)$ in field-symbol units. We continue to write
$\mathbb F$ for the working field and choose distinct elements
$z_1,\ldots,z_N\in\mathbb F$.

Let $V$ be an $L$-dimensional vector space over $\mathbb F$.
Represent its elements by coordinate columns. In the application to
the dual file space $E$, the coordinate column of a functional is
the transpose of its row representation in Section~\ref{array}.
We identify $V^t$ with $\mathbb F^{tL}$ by stacking the $t$ columns.
For $t\ge1$, put $v_i^{(t)}=(1,z_i,\ldots,z_i^{t-1})^{\mathsf T}$.
For any subspace $X_i\subseteq V$, under the identification $V\otimes\mathbb F^t\simeq V^t$, we write
\[
 x\otimes v_i^{(t)}
 =\begin{bmatrix}x\\z_i x\\\vdots\\z_i^{t-1}x\end{bmatrix},
 \qquad
 X_i\otimes v_i^{(t)}
 =\{x\otimes v_i^{(t)}:x\in X_i\}.
\]

For $\mathcal{I}\subseteq[N]$ and $X_{\mathcal{I}}=(X_i:i\in\mathcal{I})$, define
\begin{equation}\label{rankdef}
 R_t(X_{\mathcal{I}})=\dim\left(\sum_{i\in\mathcal{I}} X_i\otimes\vt i\right),
 \qquad R_0(X_{\mathcal{I}})=0,\qquad R_t(X_\varnothing)=0 .
\end{equation}
If the columns of $E_i$ form a basis of $X_i$ and $\mathcal{I}=\{1,2,3\}$,
then $R_t$ is the rank of the block matrix
\[
 \begin{bmatrix}
 E_1&E_2&E_3\\
 z_1 E_1&z_2 E_2&z_3 E_3\\
 \vdots&\vdots&\vdots\\
 z_1^{t-1}E_1&z_2^{t-1}E_2&z_3^{t-1}E_3
 \end{bmatrix}.
\]
%The following lemma is instrumental in the proof. 

The above block matrix is a special case of a block Krylov
matrix, a classical construction in polynomial interpolation
and linear systems theory; see, for example,
\cite[Sec.~7.1]{jeannerod2017computing}. 
The block matrix representation above suggests an equivalent
characterization of the lifted rank through the kernel of
a linear mapping. More precisely, consider the Cartesian product
\[
 \mathcal X=\prod_{i\in\mathcal I}X_i
 =\{(x_i)_{i\in\mathcal I}:x_i\in X_i,\ i\in\mathcal I\},
\]
which is a vector space of dimension
\[
 \dim\mathcal X=\sum_{i\in\mathcal I}\dim X_i.
\]
For each nonnegative integer $r$, define the linear mapping
$L_r:\mathcal X\to V$ by
\[
 L_r(x)=\sum_{i\in\mathcal I}z_i^r x_i,
 \qquad x=(x_i)_{i\in\mathcal I}\in\mathcal X.
\]
For $t\ge1$, consider the linear mapping from
$\mathcal X$ to $V^t$ given by
\begin{equation}\label{eq:lifted-mapping}
 x\longmapsto
 \begin{bmatrix}
 L_0(x)\\
 L_1(x)\\
 \vdots\\
 L_{t-1}(x)
 \end{bmatrix}
 =
 \sum_{i\in\mathcal I}
 \begin{bmatrix}
 x_i\\
 z_i x_i\\
 \vdots\\
 z_i^{t-1}x_i
 \end{bmatrix}.
\end{equation}
Denote the kernel of this mapping by
\begin{equation}\label{eq:lifted-kernel}
 K_t
 =\bigcap_{r=0}^{t-1}\ker L_r
 =\left\{
 x\in\mathcal X:
 \sum_{i\in\mathcal I}z_i^r x_i=0,\quad
 r=0,\ldots,t-1
 \right\}.
\end{equation}

\begin{lemma}[Basic properties of the lifted rank]
\label{lem:lifted-rank}
For any indexed family of subspaces
$X_{\mathcal I}=(X_i:i\in\mathcal I)$ and any $t\ge1$,
\begin{equation}\label{eq:lifted-rank-kernel}
 R_t(X_{\mathcal I})
 =\sum_{i\in\mathcal I}\dim X_i-\dim K_t.
\end{equation}
Furthermore,
\begin{align}
 R_1(X_{\mathcal I})
 &=\dim\left(\sum_{i\in\mathcal I}X_i\right),
 \label{eq:rank-order-one}\\
 R_t(X_{\mathcal I})
 &\le\sum_{i\in\mathcal I}\dim X_i,
 \label{eq:rank-upper}
\end{align}
where equality holds in~\eqref{eq:rank-upper}
whenever $t\ge|\mathcal I|$.
\end{lemma}

\begin{proof}
The image of the linear mapping in~\eqref{eq:lifted-mapping}
is precisely the lifted sum space
\[
 \sum_{i\in\mathcal I}X_i\otimes\vt i,
\]
whose dimension is $R_t(X_{\mathcal I})$.
Since its kernel is $K_t$, the rank--nullity theorem gives
\[
 R_t(X_{\mathcal I})+\dim K_t
 =\dim\mathcal X
 =\sum_{i\in\mathcal I}\dim X_i,
\]
establishing~\eqref{eq:lifted-rank-kernel}.

For $t=1$, we have $v_i^{(1)}=1$ for every $i$,
and~\eqref{eq:rank-order-one} follows immediately
from the definition of the lifted rank.
Inequality~\eqref{eq:rank-upper} follows from
\eqref{eq:lifted-rank-kernel} and $\dim K_t\ge0$.

It remains to show that $K_t=\{0\}$ whenever
$t\ge|\mathcal I|$. The case $\mathcal I=\varnothing$ is immediate,
so assume that $\mathcal I\ne\varnothing$.
Let $s=|\mathcal I|$ and write
$\mathcal I=\{i_1,\ldots,i_s\}$.
Suppose that $x=(x_i)_{i\in\mathcal I}\in K_t$.
Since $t\ge s$, the first $s$ equations
in~\eqref{eq:lifted-kernel} give
\[
 \sum_{j=1}^s z_{i_j}^r x_{i_j}=0,
 \qquad r=0,\ldots,s-1.
\]
Writing these equations in matrix form, we obtain
\[
 \begin{bmatrix}
 I_L & \cdots & I_L\\
 z_{i_1}I_L & \cdots & z_{i_s}I_L\\
 \vdots & & \vdots\\
 z_{i_1}^{s-1}I_L & \cdots & z_{i_s}^{s-1}I_L
 \end{bmatrix}
 \begin{bmatrix}
 x_{i_1}\\
 \vdots\\
 x_{i_s}
 \end{bmatrix}
 =0,
\]
where $I_L$ is the $L\times L$ identity matrix.
The $sL\times sL$ block matrix above is the Kronecker
product of an invertible Vandermonde matrix and $I_L$,
and is therefore invertible. It follows that
$x_{i_j}=0$ for every $j$, and hence $K_t=\{0\}$.
The desired equality now follows from
\eqref{eq:lifted-rank-kernel}.
\end{proof}

\paragraph{Example.}
Take $X_1=X_3=\spn(e_1,e_2)$ and $X_2=\spn(e_1,e_3)$,
where $e_1,e_2,e_3$ are linearly independent.
To compute the lifted rank, we group the lifted basis vectors
according to the underlying basis vectors.
Since $e_1,e_2,e_3$ are linearly independent, the
subspaces spanned by the three groups form a direct sum.
We can therefore compute their dimensions separately
and add them together.

For example, $e_1$ belongs to all three subspaces,
and hence its contribution to the lifted rank is
\[
 \dim\spn\bigl(
 e_1\otimes v_1^{(t)},
 e_1\otimes v_2^{(t)},
 e_1\otimes v_3^{(t)}
 \bigr)
 =
 \dim\spn\bigl(
 v_1^{(t)},v_2^{(t)},v_3^{(t)}
 \bigr)
 =\min(t,3),
\]
where the last equality follows from the Vandermonde
structure. Similarly, $e_2$ belongs to $X_1$ and $X_3$
and thus contributes $\min(t,2)$ dimensions, whereas
$e_3$ belongs only to $X_2$ and contributes one dimension
for every $t\ge 1$.

The resulting lifted ranks are summarized below.
\begin{center}
\begin{tabular}{@{}lrrrr@{}}
\toprule
& $e_1$ & $e_2$ & $e_3$ & Total\\
\midrule
$R_1$ & 1 & 1 & 1 & 3\\
$R_2$ & 2 & 2 & 1 & 5\\
$R_3$ & 3 & 2 & 1 & 6\\
\bottomrule
\end{tabular}
\end{center}
Thus, as the tensor order increases, the lifted rank
increases from the dimension of the sum of the three
subspaces to the sum of their individual dimensions.

\subsection{Reduction of the Tensor Order}\label{quotient}
Suppose that $X_i\subseteq W$ for every $i\in\mathcal I$.
We wish to determine how many additional dimensions the lifted
subspaces $X_i\otimes v_i^{(t)}$, $i\in\mathcal I$, contribute
to the lifted subspace $W\otimes v_\ell^{(t)}$, where
$\ell\notin\mathcal I$. Note that even though $X_i\subseteq W$, $X_i\otimes v_i^{(t)}\not\subseteq W\otimes v_\ell^{(t)}$ in general.

\begin{lemma}[Reduction of the tensor order]\label{quot}
If $X_i\subseteq W\subseteq V$ for all $i\in\mathcal I$ and
$\ell\in[N]\setminus\mathcal I$,
then for every $t\ge1$,
\begin{equation}\label{quotform}
 \dim\left(W\otimes v_\ell^{(t)}
       +\sum_{i\in\mathcal I}X_i\otimes v_i^{(t)}\right)
 =\dim W+R_{t-1}(X_{\mathcal I}).
\end{equation}
\end{lemma}

\begin{proof}
At $t=1$ the sum is $W$ and $R_0(X_{\mathcal I})=0$, and the equality holds trivially. For $t\ge2$ define the linear mapping $Q_\ell:W^t\to W^{t-1}$ by
\[
 Q_\ell(y_0,\ldots,y_{t-1})
   =(y_1-z_\ell y_0,\ldots,y_{t-1}-z_\ell y_{t-2}).
\]
By definition, a vector $(y_0,\ldots,y_{t-1})\in W^t$
belongs to $\ker Q_\ell$ if and only if
\[
 y_{r+1}=z_\ell y_r,\qquad r=0,\ldots,t-2.
\]
Equivalently, $y_r=z_\ell^r y_0$ for every
$r=0,\ldots,t-1$. Thus
\[
 \ker Q_\ell
 =\left\{
 \begin{bmatrix}
 y_0\\
 z_\ell y_0\\
 \vdots\\
 z_\ell^{t-1}y_0
 \end{bmatrix}
 : y_0\in W
 \right\}
 =W\otimes v_\ell^{(t)}.
\]
For $x\in X_i$ we have
\[
 Q_\ell(x\otimes v_i^{(t)})
    =(z_i-z_\ell)(x\otimes v_i^{(t-1)}).
\]
Since $z_i-z_\ell\ne0$ for every $i\in\mathcal I$,
and multiplication by a nonzero scalar leaves a subspace
unchanged, we have
\[
 Q_\ell\bigl(X_i\otimes v_i^{(t)}\bigr)
 =X_i\otimes v_i^{(t-1)},\qquad i\in\mathcal I.
\]
Consequently, by the linearity of $Q_\ell$,
\[
 Q_\ell\left(
 W\otimes v_\ell^{(t)}
 +\sum_{i\in\mathcal I}X_i\otimes v_i^{(t)}
 \right)
 =\sum_{i\in\mathcal I}X_i\otimes v_i^{(t-1)}.
\]
Write $S$ for the sum in~\eqref{quotform}. Thus
$\dim Q_\ell(S)=R_{t-1}(X_{\mathcal I})$. Since
$\ker Q_\ell=W\otimes v_\ell^{(t)}\subseteq S$, the restriction to
$S$ has the same kernel, of dimension $\dim W$. Rank--nullity gives
\[
 \dim S=\dim\ker(Q_\ell|_S)+\dim Q_\ell(S)
       =\dim W+R_{t-1}(X_{\mathcal I}).\qedhere
\]
\end{proof}

\subsection{Deletion Inequality}\label{kernel}
The preceding lemma relates the lifted ranks at orders $t$
and $t-1$ by introducing an additional lifted subspace.
We next establish a relation between the lifted ranks at
orders $t$ and $t+1$ by considering the effect of removing
individual subspaces from the family $X_{\mathcal I}$.
More precisely, for each $i\in\mathcal I$, the quantity
\[
 R_t(X_{\mathcal I})
 -R_t(X_{\mathcal I\setminus\{i\}})
\]
measures the reduction in the lifted rank when $X_i$ is
removed. The following lemma relates the sum of these
reductions to the increase in the lifted rank when the
tensor order is increased from $t$ to $t+1$.

\begin{lemma}[Deletion inequality]\label{deletion}
For any indexed family $X_{\mathcal I}$ and $t\ge1$,
\begin{equation}\label{del}
 \sum_{i\in\mathcal I}
 \bigl[R_t(X_{\mathcal I})-R_t(X_{\mathcal I\setminus\{i\}})\bigr]
 \le (t+1)R_t(X_{\mathcal I})-tR_{t+1}(X_{\mathcal I}).
\end{equation}
\end{lemma}

\begin{proof}

We examine the effect of removing a subspace and that of increasing the tensor
order through the corresponding changes in the kernel. 

For each $i\in\mathcal I$, let
$\pi_i:\mathcal X\to X_i$ denote the coordinate projection
defined by
\[
 \pi_i(x)=x_i.
\]
Removing $X_i$ from the family $X_{\mathcal I}$ is
equivalent to imposing the additional constraint $x_i=0$.
Consequently, the dimension of the domain decreases by
$\dim X_i$, and the kernel becomes
\[
 K_t\cap\ker\pi_i.
\]
Applying the rank--nullity theorem to the restriction of
$\pi_i$ to $K_t$ gives
\[
 \dim(K_t\cap\ker\pi_i)
 =\dim K_t-\dim\pi_i(K_t).
\]
Thus the dimension of the kernel decreases by
$\dim\pi_i(K_t)$. It follows from
\eqref{eq:lifted-rank-kernel} that
\begin{equation}\label{eq:rank-removal}
 R_t(X_{\mathcal I})
 -R_t(X_{\mathcal I\setminus\{i\}})
 =\dim X_i-\dim\pi_i(K_t).
\end{equation}
Summing over $i\in\mathcal I$ yields
\begin{align*}
 &\sum_{i\in\mathcal I}
 \left[R_t(X_{\mathcal I})
 -R_t(X_{\mathcal I\setminus\{i\}})\right]\\
 &\qquad=
 \sum_{i\in\mathcal I}\dim X_i
 -\sum_{i\in\mathcal I}\dim\pi_i(K_t)\\
 &\qquad=
 R_t(X_{\mathcal I})+\dim K_t
 -\sum_{i\in\mathcal I}\dim\pi_i(K_t),
\end{align*}
where the last equality follows from
\eqref{eq:lifted-rank-kernel}. 
Consequently, to establish~\eqref{del}, it suffices to show
that
\begin{equation}\label{eq:kernelestimate}
 \sum_{i\in\mathcal I}\dim\pi_i(K_t)
 \ge
 \dim K_t
 +t\left[R_{t+1}(X_{\mathcal I})
          -R_t(X_{\mathcal I})\right].
\end{equation}

Increasing the tensor order from $t$ to $t+1$ imposes
one additional constraint on the kernel, namely $L_t(x)=0$.
Thus
\[
 K_{t+1}=K_t\cap\ker L_t\subseteq K_t.
\]
Let $B$ be a complementary subspace of $K_{t+1}$ in $K_t$,
i.e.,
\[
 K_t=K_{t+1}+B,\qquad K_{t+1}\cap B=\{0\}.
\]
By~\eqref{eq:lifted-rank-kernel},
\begin{equation}\label{eq:rank-increase}
 \dim B
 =\dim K_t-\dim K_{t+1}
 =R_{t+1}(X_{\mathcal I})-R_t(X_{\mathcal I}).
\end{equation}
Moreover, $L_t$ is injective on $B$. To see this,
suppose that $x\in B$ satisfies $L_t(x)=0$.
Since $B\subseteq K_t$, we already have
\[
 L_r(x)=0,\qquad r=0,\ldots,t-1.
\]
Together with $L_t(x)=0$, this implies that
$x\in K_{t+1}$. However, since
$B\cap K_{t+1}=\{0\}$, we must have $x=0$.
Thus the restriction of $L_t$ to $B$ has a trivial
kernel and is therefore injective.

Since the dimension of a Cartesian product of vector
spaces is the sum of their dimensions, the desired
inequality~\eqref{eq:kernelestimate} can equivalently
be written as
\[
 \sum_{i\in\mathcal I}\dim\pi_i(K_t)
 =\dim\left(\prod_{i\in\mathcal I}\pi_i(K_t)\right)
 \ge \dim(K_t\times B^t)
 =\dim K_t+t\dim B.
\]
It therefore suffices to construct an injective linear
mapping from $K_t\times B^t$ into
$\prod_{i\in\mathcal I}\pi_i(K_t)$. For each nonnegative integer $s$, define the linear
mapping $D_s:\mathcal X\to\mathcal X$ by
\[
 D_s(x)=(z_i^s x_i)_{i\in\mathcal I},
 \qquad x=(x_i)_{i\in\mathcal I}\in\mathcal X,
\]
where $D_0$ is the identity mapping.
Observe that, for any nonnegative integers $r$ and $s$,
\begin{equation}\label{eq:shift-identity}
 L_r(D_s(x))
 =\sum_{i\in\mathcal I}z_i^r(z_i^s x_i)
 =\sum_{i\in\mathcal I}z_i^{r+s}x_i
 =L_{r+s}(x).
\end{equation}

For any $x\in K_t$, we have $x_i\in\pi_i(K_t)$.
Since $\pi_i(K_t)$ is a subspace, we also have
$z_i^s x_i\in\pi_i(K_t)$. Consequently,
\[
 D_s(x)\in\prod_{i\in\mathcal I}\pi_i(K_t),
 \qquad x\in K_t,\quad s\ge0.
\]
In particular, since $B\subseteq K_t$, the following
linear mapping is well defined:
\[
 \begin{aligned}
 \quad K_t\times B^t
 &\longrightarrow
 \prod_{i\in\mathcal I}\pi_i(K_t),\\
 (y,x^{(1)},\ldots,x^{(t)})
 &\longmapsto
 y+\sum_{s=1}^t D_s(x^{(s)}).
 \end{aligned}
\]

We next show that this linear mapping is injective.
Suppose that
\begin{equation}\label{eq:shift-dependence}
 y+\sum_{s=1}^t D_s(x^{(s)})=0,
\end{equation}
where $y\in K_t$ and $x^{(s)}\in B$ for $1\le s\le t$.
If any $x^{(s)}$ is nonzero, choose the largest such $s$.
Apply $L_{t-s}$ to~\eqref{eq:shift-dependence}. By
\eqref{eq:shift-identity},
\[
 0=L_{t-s}(y)+\sum_{j=1}^s L_{t-s+j}(x^{(j)})
   =L_t(x^{(s)}).
\]
Indeed, $x^{(j)}=0$ for $j>s$ by the choice of $s$.
Moreover, since $y,x^{(j)}\in K_t$, we have
$L_{t-s}(y)=0$ and
$L_{t-s+j}(x^{(j)})=0$ for $1\le j<s$. Since $L_t$ is injective
on $B$, this contradicts $x^{(s)}\ne0$. Thus every $x^{(s)}$
is zero, and~\eqref{eq:shift-dependence} now gives $y=0$.
This proves injectivity.

Comparing the dimensions of the domain and codomain
of the constructed linear mapping, we conclude that
\[
 \sum_{i\in\mathcal I}\dim\pi_i(K_t)
 \ge \dim K_t+t\dim B.
\]
Together with~\eqref{eq:rank-increase}, this
proves~\eqref{eq:kernelestimate} and completes the proof.
\end{proof}

\section{Proof of Theorem~\ref{main}}\label{sec:proof}\label{lastcut}

\subsection{Bounds on Averaged Lifted Packet Ranks}\label{average}\label{compare}

Fix the $N=d+1$ nodes of Section~\ref{array}. For each destination $i$, the helper set is
$[N]\setminus\{i\}$. We group the repair packets by sender,
so that each group corresponds to a row of Fig.~\ref{fig:repair-array}.

For a helper $\ell$ and a set of destinations
$\mathcal I\subseteq[N]\setminus\{\ell\}$, let
$P_{\ell,\mathcal I}=(P_{\ell i})_{i\in\mathcal I}$ denote the
family of packet spaces in row $\ell$ indexed by $\mathcal I$.
Its order-$t$ lifted rank is
\[
 R_t(P_{\ell,\mathcal I})
 =\dim\left(\sum_{i\in\mathcal I}P_{\ell i}\otimes v_i^{(t)}\right),
 \qquad t\ge1.
\]
Choose $\ell$ uniformly from $[N]$ and then choose $\mathcal I$
uniformly among the $j$-subsets of $[N]\setminus\{\ell\}$.
For $0\le j\le k$, define
\begin{equation}\label{eq:meanrank}
 \overline R_t(j)
 =\operatorname{av}_{\ell,\mathcal I:\,\ell\notin\mathcal I,\,|\mathcal I|=j}
 R_t(P_{\ell,\mathcal I}),\qquad
 \overline R_t({<}k)=\sum_{h=1}^{k-1}\overline R_t(h).
\end{equation}
Thus $\overline R_t(k)$ is the average rank for $k$ destinations,
whereas $\overline R_t({<}k)$ is the sum of the averages for
$1,\ldots,k-1$ destinations. By~\eqref{rankdef},
$\overline R_t(0)=\overline R_0(j)=0$.

Recall from~\eqref{eq:average-ranks} that $a$ and $b$ are the
average dimensions of a storage space and a repair packet space,
respectively. The expected sum of the dimensions of the $j$ packet
spaces is $jb$. Hence Lemma~\ref{lem:lifted-rank} gives
\begin{equation}\label{terminal}
 \overline R_t(j)\le jb,\qquad
 \overline R_t(k)\le kb,\qquad
 \overline R_t({<}k)\le\binom{k}{2}b.
\end{equation}
The first bound holds with equality for $j\le t$.

The next proposition relates the two quantities
$\overline R_t(k)$ and $\overline R_t({<}k)$ at consecutive
tensor orders.
\begin{proposition}[Ordered repair and averaged deletion]\label{prop:comparisons}
For every integer $t\ge1$,
\begin{align}
 &tM+\overline R_{t-1}({<}k)
 \le (t-1)ka+(N-k)\overline R_t(k)+\overline R_t({<}k),
 \label{eq:orderedrank}\\
 &(k-t-1)\overline R_t(k)
 +t\bigl[\overline R_{t+1}(k)+\overline R_{t+1}({<}k)\bigr]
 \le (t+2)\overline R_t({<}k).
 \label{eq:averagedeletion}
\end{align}
\end{proposition}
Although both inequalities hold for every $t\ge1$, in the
proof of Theorem~\ref{main} we will use the ordered repair
inequality~\eqref{eq:orderedrank} for $1\le t\le k$ and
the averaged deletion inequality~\eqref{eq:averagedeletion}
for $1\le t\le k-1$.

\begin{proof}
\emph{Ordered repair.}
Fix a recovery set $\mathcal K$ and an arbitrary ordering
$i_1,\ldots,i_k$ of its elements. 
For each node $i\in\mathcal K$, consider its exact repair
using the other $N-1$ nodes in $[N]$ as helpers. The exact-repair requirement implies the subspace inclusion
\[
 W_i\subseteq\sum_{\ell\ne i}P_{\ell i}.
\]
Consequently, for every $x\in W_i$, there exist vectors
$p_{\ell i}\in P_{\ell i}$ such that
\begin{align}
 x-\sum_{\ell\ne i}p_{\ell i}=0.\label{eqn:xpi}
\end{align}
We will exploit these linear relations for all $k$ nodes
in $\mathcal K$, considering them successively in the
order $i_1,\ldots,i_k$.
Specifically, define the linear map
\[
 \sigma_t(y_1,\ldots,y_N)=\sum_{\ell=1}^N y_\ell\in E^t,
 \qquad
 y_\ell\in
 \begin{cases}
 W_\ell^t, & \ell\in\mathcal K,\\[2pt]
 \displaystyle\sum_{i\in\mathcal K}P_{\ell i}\otimes v_i^{(t)},
    & \ell\notin\mathcal K.
 \end{cases}
\]
We first show that $\sigma_t$ is surjective.
By the file reconstruction requirement, we have
\[
 \sum_{\ell\in\mathcal K}W_\ell=E.
\]
Consequently,
\[
 \sum_{\ell\in\mathcal K}W_\ell^t
 =\left(\sum_{\ell\in\mathcal K}W_\ell\right)^t
 =E^t.
\]
Indeed, each of the $t$ vectors in an element of $E^t$
can be independently expressed as a sum of vectors from
the subspaces $W_\ell$, $\ell\in\mathcal K$.
Thus, even by setting $y_\ell=0$ for all
$\ell\notin\mathcal K$, the sum
$\sum_{\ell=1}^N y_\ell$ can attain every element of $E^t$.
It follows that
\[
 \dim\operatorname{im}\sigma_t=\dim E^t=tM.
\]

On the other hand, since the domain of $\sigma_t$ is a
Cartesian product of linear subspaces, its dimension is
\[
 \dim\operatorname{dom}\sigma_t
 =t\sum_{\ell\in\mathcal K}\dim W_\ell
   +\sum_{\ell\notin\mathcal K}R_t(P_{\ell,\mathcal K}).
\]
Applying the rank--nullity theorem, we obtain
\begin{equation}\label{eq:kernelrank}
 \begin{aligned}
 \dim\ker\sigma_t
 &=\dim\operatorname{dom}\sigma_t
   -\dim\operatorname{im}\sigma_t\\
 &=t\left(\sum_{\ell\in\mathcal K}\dim W_\ell-M\right)
   +\sum_{\ell\notin\mathcal K}R_t(P_{\ell,\mathcal K}).
 \end{aligned}
\end{equation}

We next derive a lower bound on $\dim\ker\sigma_t$ using
the exact-repair requirement. Taking the tensor product of both sides of~(35)
with $v_i^{(t)}$ gives
\[
 x\otimes v_i^{(t)}
 -\sum_{\ell\ne i}p_{\ell i}\otimes v_i^{(t)}=0.
\]
Accordingly, define the $N$-tuple $(y_1,\ldots,y_N)$ by
\[
 y_\ell=
 \begin{cases}
 x\otimes v_i^{(t)}, & \ell=i,\\
 -p_{\ell i}\otimes v_i^{(t)}, & \ell\ne i.
 \end{cases}
\]
Since $P_{\ell i}\subseteq W_\ell$ and $i\in\mathcal K$,
this tuple belongs to the domain of $\sigma_t$.
Moreover,
\[
 \sigma_t(y_1,\ldots,y_N)
 =\sum_{\ell=1}^N y_\ell=0,
\]
and hence $(y_1,\ldots,y_N)\in\ker\sigma_t$. For each $i\in\mathcal K$, let $\mathcal R_i$ denote
the linear span of all such tuples as $x$ ranges over
$W_i$ and the vectors $p_{\ell i}$ range over all
valid decompositions of $x$. It follows that
\[
 \sum_{i\in\mathcal K}\mathcal R_i
 \subseteq\ker\sigma_t.
\]

To obtain a lower bound on the dimension of
$\sum_{i\in\mathcal K}\mathcal R_i$, we introduce the
subspaces $\mathcal R_{i_1},\ldots,\mathcal R_{i_k}$
successively and examine the increase in dimension at
each step. For $j=1,\ldots,k$, define
\[
 \mathcal A_j=\sum_{h=1}^{j}\mathcal R_{i_h},
 \qquad \mathcal A_0=\{0\}.
\]
Then
\[
 \dim\ker\sigma_t
 \ge \dim\mathcal A_k
 =\sum_{j=1}^k
 \bigl(\dim\mathcal A_j-\dim\mathcal A_{j-1}\bigr).
\]
We next derive a lower bound on each term in this sum.

Fix $1\le j\le k$ and write $i=i_j$ and
$\mathcal I=\{i_1,\ldots,i_{j-1}\}$, with
$\mathcal I=\varnothing$ when $j=1$.
Consider the projection onto the $i$th component of
an $N$-tuple, defined by
\[
 \pi_i(y_1,\ldots,y_N)=y_i.
\]
We first examine the images of $\mathcal A_{j-1}$
and $\mathcal R_i$ under this projection. Since $i\notin\mathcal I$, node $i$ serves as a helper
in the repair of every node $h\in\mathcal I$.
Consequently, by the construction of $\mathcal R_h$,
the $i$th component of each generating tuple of
$\mathcal R_h$ is of the form
\[
 -p_{ih}\otimes v_h^{(t)},\qquad p_{ih}\in P_{ih}.
\]
It follows that
\[
 \pi_i(\mathcal R_h)
 \subseteq P_{ih}\otimes v_h^{(t)},
 \qquad h\in\mathcal I,
\] 
and hence
\begin{align}
 \pi_i(\mathcal A_{j-1})
 \subseteq
 \sum_{h\in\mathcal I}P_{ih}\otimes v_h^{(t)}.\label{eqn:A_i1}
\end{align}
On the other hand, the tuples used to construct
$\mathcal R_i$ have their $i$th component of the form
\[
 x\otimes v_i^{(t)},\qquad x\in W_i.
\]
Since every $x\in W_i$ admits a decomposition by
the exact-repair requirement, we have
\[
 \pi_i(\mathcal R_i)=W_i\otimes v_i^{(t)}.
\]

We next derive a lower bound on the dimension increase
$\dim\mathcal A_j-\dim\mathcal A_{j-1}$. Applying the rank-nullity theorem to the restrictions of
$\pi_i$ to $\mathcal A_j$ and $\mathcal A_{j-1}$,
respectively, gives
\begin{align*}
 \dim\mathcal A_j
 &=\dim\pi_i(\mathcal A_j)
   +\dim(\mathcal A_j\cap\ker\pi_i),\\
 \dim\mathcal A_{j-1}
 &=\dim\pi_i(\mathcal A_{j-1})
   +\dim(\mathcal A_{j-1}\cap\ker\pi_i).
\end{align*}
Since $\mathcal A_{j-1}\subseteq\mathcal A_j$, we have
\[
 \mathcal A_{j-1}\cap\ker\pi_i
 \subseteq\mathcal A_j\cap\ker\pi_i.
\]
Subtracting the preceding two identities therefore yields
\begin{equation}\label{eq:projection-increment}
 \dim\mathcal A_j-\dim\mathcal A_{j-1}
 \ge\dim\pi_i(\mathcal A_j)
    -\dim\pi_i(\mathcal A_{j-1}).
\end{equation}

Moreover, since $\mathcal A_j=\mathcal A_{j-1}+\mathcal R_i$,
the linearity of $\pi_i$ gives
\[
 \pi_i(\mathcal A_j)
 =\pi_i(\mathcal A_{j-1})+W_i\otimes v_i^{(t)}.
\]
Recall (\ref{eqn:A_i1}) and apply the standard dimension identity
\[
 \dim(U+V)-\dim V
 =\dim U-\dim(U\cap V)
\]
twice, from which we obtain
\begin{align*}
 &\dim\pi_i(\mathcal A_j)
  -\dim\pi_i(\mathcal A_{j-1})\\
 &\quad=\dim(W_i\otimes v_i^{(t)})
  -\dim\left((W_i\otimes v_i^{(t)})
      \cap\pi_i(\mathcal A_{j-1})\right)\\
 &\quad\ge\dim(W_i\otimes v_i^{(t)})
  -\dim\left((W_i\otimes v_i^{(t)})
      \cap\sum_{h\in\mathcal I}P_{ih}\otimes v_h^{(t)}\right)\\
 &\quad=\dim\left(W_i\otimes v_i^{(t)}
      +\sum_{h\in\mathcal I}P_{ih}\otimes v_h^{(t)}\right)
      -R_t(P_{i,\mathcal I})\\
 &\quad=\dim W_i+R_{t-1}(P_{i,\mathcal I})
      -R_t(P_{i,\mathcal I}),
\end{align*}
where the last equality follows from
Lemma~\ref{quot}, since $P_{ih}\subseteq W_i$ for every
$h\in\mathcal I$ and $i\notin\mathcal I$.

Combining this result with~\eqref{eq:projection-increment},
we conclude that
\[
 \dim\mathcal A_j-\dim\mathcal A_{j-1}
 \ge\dim W_i+R_{t-1}(P_{i,\mathcal I})
      -R_t(P_{i,\mathcal I}).
\]

We can now sum these lower bounds over all $k$ steps.
Writing $\mathcal I_j=\{i_1,\ldots,i_{j-1}\}$, we obtain
\begin{equation}\label{eq:kernel-lower-bound}
 \begin{aligned}
 \dim\ker\sigma_t
 &\ge\sum_{j=1}^k\dim W_{i_j}+\sum_{j=1}^k
 \bigl[R_{t-1}(P_{i_j,\mathcal I_j})
       -R_t(P_{i_j,\mathcal I_j})\bigr].
 \end{aligned}
\end{equation}

The bound above was developed for a specific choice of $\mathcal{K}$, but the bound stated in the proposition is averaged over all ordered choices of $k$ distinct nodes from $[N]$; therefore, an additional averaging step is necessary. For~\eqref{eq:kernel-lower-bound}, observe that $i_j$
is uniformly distributed over $[N]$, and conditioned
on $i_j=i$, the set $\mathcal I_j$ is uniformly
distributed over all $(j-1)$-subsets of
$[N]\setminus\{i\}$. Thus, by the definitions of
the averaged ranks,
\begin{align*}
 \operatorname{av}\dim\ker\sigma_t
 &\ge ka+\sum_{j=1}^k
 \bigl[\overline R_{t-1}(j-1)
       -\overline R_t(j-1)\bigr]\\
 &=ka+\overline R_{t-1}({<}k)
       -\overline R_t({<}k).
\end{align*}
For~\eqref{eq:kernelrank}, observe that there are
$N-k$ helpers outside $\mathcal K$. Conditioned on
$\ell\notin\mathcal K$, the set $\mathcal K$ is
uniformly distributed over all $k$-subsets of
$[N]\setminus\{\ell\}$. Consequently,
\[
 \operatorname{av}\dim\ker\sigma_t
 =t(ka-M)+(N-k)\overline R_t(k).
\]
Combining the preceding two relations gives
\[
 ka+\overline R_{t-1}({<}k)-\overline R_t({<}k)
 \le t(ka-M)+(N-k)\overline R_t(k).
\]
Rearranging yields~\eqref{eq:orderedrank}.

\smallskip\noindent
\emph{Averaged deletion.}
For each $1\le j\le k$, apply Lemma~\ref{deletion} to the family $P_{\ell,\mathcal I}$
with $|\mathcal I|=j$. Deleting a uniformly chosen destination
from a uniform $j$-subset leaves a uniform $(j-1)$-subset.
Averaging over $\ell$ and $\mathcal I$ therefore gives
\begin{equation}\label{eq:singledeletion}
 j\bigl[\overline R_t(j)-\overline R_t(j-1)\bigr]
 \le(t+1)\overline R_t(j)-t\overline R_{t+1}(j).
\end{equation}
Summing over $j=1,\ldots,k$ gives
\begin{align*}
 k\overline R_t(k)-\overline R_t({<}k)
 &\le(t+1)\bigl[\overline R_t(k)+\overline R_t({<}k)\bigr]\\
 &\quad-t\bigl[\overline R_{t+1}(k)+\overline R_{t+1}({<}k)\bigr],
\end{align*}
which is equivalent to~\eqref{eq:averagedeletion}.
\end{proof}

\subsection{Induction on the Segment Index}\label{cancel}

Keep $k$ and $d$ fixed. We start with the minimum-bandwidth
bound, indexed by $m=0$, and then prove the bounds for segments
$m=1,\ldots,k-1$. At each step we retain two lifted ranks for
use in the next step.

\paragraph{Base case ($m=0$).}
Consider the repair messages
\[
 \bigl\{\mathsf S_{\ell\to i}:1\le i\le k,\ i<\ell\le N\bigr\}.
\]
Their packet spaces occupy the entries below the diagonal in the
first $k$ columns of the repair array illustrated in
Fig.~\ref{fig:repair-array}.
We show that these messages suffice to recover the file.

First, the messages from nodes $2,\ldots,N$ to node $1$ determine
$\mathsf W_1$. We can now compute $\mathsf S_{1\to2}$ from
$\mathsf W_1$. Together with the available messages from nodes
$3,\ldots,N$ to node $2$, this determines $\mathsf W_2$.
In general, once $\mathsf W_1,\ldots,\mathsf W_{i-1}$ are known,
we can compute all the messages to node $i$ from nodes
$1,\ldots,i-1$. The messages from nodes $i+1,\ldots,N$ are
already available. Exact repair thus determines $\mathsf W_i$.
Proceeding through node $k$, we obtain the contents of $k$ nodes
and hence recover the file.

The collected messages therefore have joint rank $M$. Grouping
them by sender and bounding the joint rank by the sum of the
ranks of the groups gives
\[
 M\le \sum_{\ell=k+1}^N R_1(P_{\ell,[k]})
       +\sum_{\ell=2}^k R_1(P_{\ell,[\ell-1]}).
\]
Each of the $N-k$ senders outside $[k]$ contributes packets to
all $k$ destinations. Each sender $\ell\in[k]$ contributes
packets to its $\ell-1$ predecessors. Averaging over all
permutations of the $N$ nodes gives
\begin{equation}\label{eq:orderone}
 M\le (N-k)\overline R_1(k)+\overline R_1({<}k).
\end{equation}
This is precisely the ordered repair inequality~\eqref{eq:orderedrank}
at $t=1$. Applying~\eqref{terminal} gives
\[
 M\le\left[(N-k)k+\binom{k}{2}\right]b
   =\left[kd-\binom{k}{2}\right]b
   \le\left[kd-\binom{k}{2}\right]\beta.
\]
Mode one attains this bound since $B_1=1$ and
$F_1=kd-\binom{k}{2}$. To proceed to the first segment, we
return to~\eqref{eq:orderone} and retain both order-one ranks.

\paragraph{An example: $(k,d)=(4,5)$.}\label{example}
Here $N-k=2$, so the base case gives
\[
 M\le 2\overline R_1(4)+\overline R_1({<}4).
\]
Averaged deletion~\eqref{eq:averagedeletion} at $t=1$ gives
\[
 2\overline R_1(4)+\overline R_2(4)+\overline R_2({<}4)
 \le 3\overline R_1({<}4).
\]
Adding these two inequalities eliminates $\overline R_1(4)$,
leaving
\[
 M+\overline R_2(4)+\overline R_2({<}4)
 \le 4\overline R_1({<}4).
\]
Ordered repair~\eqref{eq:orderedrank} at $t=2$ gives
\[
 2M+\overline R_1({<}4)
 \le 4a+2\overline R_2(4)+\overline R_2({<}4).
\]
Adding four times this last inequality to the preceding one
eliminates $\overline R_1({<}4)$ and gives
\begin{equation}\label{eq:first-step-example}
 9M\le16a+7\overline R_2(4)+3\overline R_2({<}4).
\end{equation}
Applying~\eqref{terminal} now gives $9M\le16a+46b$, the bound
for the first segment. To prove the second segment, we start
from~\eqref{eq:first-step-example} and eliminate its two
order-two ranks in the same way.

\paragraph{Induction statement.}
Following the example, we shall 
prove, for $0\le m\le k-1$, by induction that
\begin{equation}\label{eq:rankinduction}
 \begin{aligned}
 \binom{m+2}{2}M
 &\le \binom{m+1}{2}\bigl[N-2(d-k)\eta_m\bigr]a\\
 &\quad+\bigl[N-k+m(d-k)\eta_m\bigr]\overline R_{m+1}(k)
       +\overline R_{m+1}({<}k).
 \end{aligned}
\end{equation}
We will choose $0<\eta_m\le1/2$ for $m\ge1$; set $\eta_0=0$. Replacing the
two ranks by their upper bounds in~\eqref{terminal} gives
\begin{equation}\label{eq:stoprank}
 \begin{aligned}
 \binom{m+2}{2}M
 &\le N\binom{m+1}{2}a+\left[kd-\binom{k}{2}\right]b\\
 &\quad-m(d-k)\eta_m\bigl[(m+1)a-kb\bigr].
 \end{aligned}
\end{equation}
The case $m=0$ was established above, since~\eqref{eq:rankinduction} then reduces
to~\eqref{eq:orderone}.

\paragraph{Step from $m-1$ to $m$.}
Suppose that~\eqref{eq:rankinduction} holds at $m-1$,
where $1\le m\le k-1$. Define
\begin{equation}\label{eq:eta}
 \eta_m=
 \frac{N-k+(m-1)(d-k)\eta_{m-1}}
 {2\bigl[N-k+(m-1)(d-k)\eta_{m-1}\bigr]+k-m-1}.
\end{equation}
Since $N-k\ge1$, $\eta_{m-1}\ge0$, and $k-m-1\ge0$,
we have $0<\eta_m\le1/2$, with equality at $1/2$
if and only if $m=k-1$. We take a nonnegative linear combination of the following
three inequalities with the indicated weights.
\begin{center}
\begin{tabular}{@{}lc@{}}
\toprule
Inequality & Weight\\
\midrule
Induction hypothesis~\eqref{eq:rankinduction} at $m-1$
 & $1-2\eta_m$\\
Averaged deletion~\eqref{eq:averagedeletion} at $t=m$
 & $\eta_m$\\
Ordered repair~\eqref{eq:orderedrank} at $t=m+1$
 & $1+m\eta_m$\\
\bottomrule
\end{tabular}
\end{center}

The terms involving $\overline R_m(k)$ and
$\overline R_m({<}k)$ cancel, respectively, since
\begin{align*}
 (1-2\eta_m)\bigl[N-k+(m-1)(d-k)\eta_{m-1}\bigr]
 &=(k-m-1)\eta_m,\\
 (1-2\eta_m)+(m+2)\eta_m
 &=1+m\eta_m,
\end{align*}
where the first identity follows from~\eqref{eq:eta}.

Collecting the coefficients of $M$,
$\overline R_{m+1}(k)$, and
$\overline R_{m+1}({<}k)$, respectively, gives
\begin{align*}
 (1-2\eta_m)\binom{m+1}{2}+(1+m\eta_m)(m+1)
 &=\binom{m+2}{2},\\
 (1+m\eta_m)(N-k)-m\eta_m
 &=N-k+m(d-k)\eta_m,\\
 (1+m\eta_m)-m\eta_m&=1.
\end{align*}
Finally, using~\eqref{eq:eta},
the coefficient of $a$ is
\begin{align}
 &(1-2\eta_m)\binom{m}{2}
   \bigl[N-2(d-k)\eta_{m-1}\bigr]
   +(1+m\eta_m)mk\notag\\
 &\quad=(1-2\eta_m)\left[\binom{m}{2}N+m(N-k)\right]
   -m(k-m-1)\eta_m+(1+m\eta_m)mk\notag\\
 &\quad=\binom{m+1}{2}
   \bigl[N-2(d-k)\eta_m\bigr].\label{eqn:coefficienta}
\end{align}
This establishes~\eqref{eq:rankinduction} at $m$,
and hence~\eqref{eq:stoprank}.

\paragraph{Identification of the segment bounds.}
It remains to show that~\eqref{eq:stoprank} is equivalent
to the corresponding bound in Theorem~\ref{main} after
replacing $a$ and $b$ by $\alpha$ and $\beta$,
respectively, and normalizing by $M$.

For each $0\le j\le k-1$, define the linear function
\[
 f_j(a,b)
 =
 \frac{
 N\binom{j+1}{2}a
 +\left[kd-\binom{k}{2}\right]b
 -j(d-k)\eta_j\bigl[(j+1)a-kb\bigr]
 }{\binom{j+2}{2}}.
\]
Thus (44) can be written as
\[
 M\le f_m(a,b),\qquad 0\le m\le k-1.
\]
In particular, since $\eta_0=0$, we have
\[
 f_0(a,b)=\left[kd-\binom{k}{2}\right]b.
\]
We claim that
\begin{equation}\label{eq:endpoint-identities}
 f_m(A_m,B_m)=F_m,\qquad
 f_m(A_{m+1},B_{m+1})=F_{m+1},
\end{equation}
for $1\le m\le k-1$.

To establish (\ref{eq:endpoint-identities}), we first verify that, for
$1\le m\le k-1$,
\begin{align*}
 \binom{m+2}{2}f_m(a,b)
 &= (1-2\eta_m)\binom{m+1}{2}f_{m-1}(a,b)\\
 &\quad +(1+m\eta_m)
 \bigl(mka+k(d-k+1)b\bigr).
\end{align*}
Since both sides are linear in $a$ and $b$, it suffices
to compare their coefficients. The coefficients of $a$ agree by the calculation in (\ref{eqn:coefficienta}). For the coefficients of $b$,
using the definition of $f_m$ and the identity
\[
 kd-\binom{k}{2}=k(N-k)+\binom{k}{2},
\]
we find that the coefficient on the right-hand side
minus that on the left-hand side is
\[
 k\Bigl\{
 (1-2\eta_m)
 \bigl[N-k+(m-1)(d-k)\eta_{m-1}\bigr]
 -(k-m-1)\eta_m
 \Bigr\}=0,
\]
where the equality follows from (\ref{eq:eta}).
This establishes the recursion.

% To see this, observe that the weighted combination
% used in the induction gives
% \begin{align*}
%  \binom{m+2}{2}f_m(a,b)
%  &=(1-2\eta_m)\binom{m+1}{2}f_{m-1}(a,b)\\
%  &\quad+(1+m\eta_m)(mka+k(d-k+1)b).
% \end{align*}
% Indeed, formally substituting
% $\overline R_t(k)=kb$ and
% $\overline R_t({<}k)=\binom{k}{2}b$
% for $t=m,m+1$ in the three inequalities
% makes averaged deletion an identity and reduces
% ordered repair to
% \[
%  (m+1)M\le mka+k(d-k+1)b.
% \]

Since $f_0(A_1,B_1)=F_1$, we proceed by induction.
Suppose that $f_{m-1}(A_m,B_m)=F_m$.
Using~\eqref{eq:modefacts}, we obtain
\begin{align*}
 \binom{m+2}{2}f_m(A_m,B_m)
 &=(1-2\eta_m)\binom{m+1}{2}F_m+(1+m\eta_m)(m+1)F_m\\
 &=\binom{m+2}{2}F_m.
\end{align*}
Thus $f_m(A_m,B_m)=F_m$.

Furthermore, from~\eqref{eq:mode-step} and the
expression for $F_m$, we have
\begin{equation}\label{eq:mode-increment}
 \begin{aligned}
 (A_{m+1},B_{m+1},F_{m+1})
 &=(d-k)(A_m,B_m,F_m)\\
 &\quad+\binom{k}{m+1}
 \left(1,\frac{m+1}{k},N-\frac{k+1}{m+2}\right).
 \end{aligned}
\end{equation}
Direct substitution into $f_m$ gives
\[
 f_m\left(1,\frac{m+1}{k}\right)
 =N-\frac{k+1}{m+2},
\]
since the term involving $\eta_m$ vanishes.
By linearity,
\[
 f_m(A_{m+1},B_{m+1})=F_{m+1},
\]
which establishes~\eqref{eq:endpoint-identities}.

Since $f_m$ is linear and
$A_mB_{m+1}-A_{m+1}B_m>0$, the two identities
in~\eqref{eq:endpoint-identities} uniquely determine
its coefficients. Solving for these coefficients gives
\[
 f_m(a,b)=
 \frac{
 (F_mB_{m+1}-F_{m+1}B_m)a
 +(A_mF_{m+1}-A_{m+1}F_m)b
 }{A_mB_{m+1}-A_{m+1}B_m}.
\]
Since both coefficients are positive, we have
\[
 M\le f_m(a,b)\le f_m(\alpha,\beta).
\]
Dividing by $M$ and rearranging yields
\eqref{eq:segment-bound}.

The two remaining inequalities in~\eqref{eq:outer-cuts}
follow from the file reconstruction requirement and the
base case of the induction, respectively. Since $\bar\alpha_1>\cdots>\bar\alpha_k=1/k$,
space sharing between successive cascade-code modes
achieves every segment of the resulting lower boundary.
For $\bar\alpha\ge\bar\alpha_1$, the minimum-bandwidth
point is achievable by the mode-one cascade code.
Together with~\eqref{eq:cascade-inner}, this establishes
\[
 \mathcal R_{n,k,d}^{\mathrm{lin}}
 =\mathcal R_{k,d}^{\mathrm{cas}},
\]
completing the proof of Theorem~\ref{main}.
\hfill$\square$

\section{Conclusion}\label{sec:conclusion}

We characterized the exact storage--repair-bandwidth
tradeoff for linear exact-repair regenerating codes for every
$n>d\ge k\ge2$. The converse matches the achievable tradeoff
of cascade codes and Moulin codes together with space sharing,
establishing their optimality within the class of linear codes. 
The information-theoretic characterization of the tradeoff
for general $(n,k,d)$ remains open; in particular, it remains to be determined whether nonlinear codes can achieve a better tradeoff than linear codes.

\section*{AI Assistance Disclosure}
This manuscript was developed through collaboration with ChatGPT, which
assisted in deriving the converse, expanding the proof, checking
the coefficient identities, and preparing the manuscript. The author verified all mathematical steps and takes full responsibility for the content of this manuscript. The proof has been formalized in Lean, and the project is available upon request. 

%\appendix
\bibliographystyle{ieeetr}
\bibliography{finite_region_references}

\end{document}